# When Stable Explanations Disagree: Disentangling Within-Model an Cross-Model Shap Feature-Ranking Stability in Tabular Classification

**Nur Wahyu Hidayat[1], Mursalim Mursalim*[2], Ali Adil Qureshi[3], Umar Ghoni[4], Imam Fadli[5], Yuniarti Lestari[6], Fitri Ayuning Tyas[7], Nazmi Maulana Hawari[8]**

[1,4,5,6,8] Department of Informatics Engineering, Faculty of Science, Technology and Health, Universitas Muhammadiyah Brebes, Indonesia
[2]Department of Computer Science, Faculty of Technology, Law, and Business, Universitas Sugeng Hartono, Indonesia
[3]Department of Computer Science, Khwaja Fareed University of Engineering & Information Technology, Pakistan
[7]Department of Information Systems, Faculty of Science, Technology and Health, Universitas Muhammadiyah Brebes, Indonesia

Email: [2]mursalim.dsc@ush.ac.id

Phone Number: xxxxx

**Abstract**

SHAP feature rankings are widely used to explain machine learning models, but their stability is usually assessed within a single model, and it is unclear whether a reproducible ranking also agrees with the ranking of another model trained on the same data. This study examines whether within-model reproducibility of global SHAP rankings implies cross-model agreement and which pipeline components drive the difference. XGBoost and Logistic Regression (LR) were trained on the UCI Adult dataset (48,842 records; group-aware split into 39,074 training and 9,768 test observations) over 30 bootstrap resamples of the training data, with SHAP values computed for 1,000 evaluation observations against 200 background observations and aggregated to 14 original variables. Agreement was measured with Spearman, Kendall tau-b, and Top-k Jaccard, within–cross differences were tested on 15 independent units, and a one-factor-at-a-time ablation varied six pipeline components. Rankings were highly reproducible within XGBoost (Spearman 0.990) and LR (0.980), whereas XGBoost–LR agreement was lower (0.845; paired difference -0.140, 95% CI -0.145 to -0.135). Age showed the largest rank displacement: XGBoost ranked it second, whereas LR placed it at an average rank of 6.9. Apart from the aggregation estimand and LR preprocessing, no ablated component closed the gap (cross-model Spearman 0.820–0.881). Reproducible SHAP rankings within a model therefore do not imply agreement between models, and global rankings should be reported together with the model, preprocessing, and aggregation rule that produced them.

## 1. INTRODUCTION

SHapley Additive exPlanations (SHAP) has become a standard tool for describing which input features drive the predictions of machine learning models used in decision support [1], [2]. Interpretability is widely regarded as a prerequisite for trusting such models in high-stakes settings [3]–[6]. Global SHAP rankings are often reported as if they characterized the prediction task itself, yet attributions depend on the model, the data representation, the observations explained, and the estimation procedure [7]–[11]. Even the computation differs between models: model-specific explainers such as TreeExplainer and LinearExplainer compute Shapley values exactly for particular model classes, model-agnostic estimators approximate them by sampling, and interventional and conditional formulations treat dependent features differently [2], [12]–[16]. Applying SHAP to two models therefore does not guarantee that the same quantity is being computed.

Whether a ranking can be trusted depends on the source of variation against which its stability is assessed. Samiei et al. [7] and Agarwal et al. [9] defined stability with respect to changes in the input, the model representation, and the predictor output; Gan et al. [8] evaluated the robustness of attributions to noise; Ibebuchi [17] calibrated reliability under spatial, resampling, and predictor-correlation uncertainty; Hasnain et al. [18] showed that explanations can change under perturbations that leave the predictions unchanged; Watson et al. [19] found that deep neural networks with identical architectures can produce distinct explanations when only the training setup changes; and Laberge et al. [20] showed that the choice of background sample alone can change SHAP-based importance. A stability claim is therefore meaningful only relative to a stated source of variation and, for a comparison between models, only if that source affects every model being compared.

Two questions are frequently conflated. Within-model reproducibility asks whether a model yields similar rankings when it is retrained under different conditions; cross-model agreement asks whether different models trained on the same data rank the features similarly. A model can be highly reproducible and still disagree with an equally reproducible alternative, so evidence for the first does not establish the second. Studies that retrain with different random seeds face a further problem: deterministic learners such as Logistic Regression (LR) return identical models for every seed, so their stability is perfect by construction and cannot be compared with that of stochastic learners. Resampling of the training data does not have this limitation.

Different models fitted to the same data need not rely on the same features. Chen et al. [21] propagated Shapley values through a series of models, work on the Rashomon effect and model indeterminacy [6], [22], [23] has shown that models of similar accuracy can produce different explanations, and empirical comparisons of global rankings across algorithms [24], [25] have reported varying degrees of agreement, and SHAP results have been shown to depend strongly on the adopted model [26]. This setting differs from the disagreement problem studied by Krishna et al. [27], in which different explanation methods are applied to the same model; here the explanation method is held fixed and the model changes. Such divergence is not necessarily an explanation failure. To the best of our knowledge, however, it has less often been related to the run-to-run variability of each model and to analyst choices such as the background sample and the aggregation rule. What remains less developed is an evaluation that measures within-model and cross-model agreement under the same source of variation, quantifies the uncertainty of their difference, and tests which pipeline components (the explainer, the background and evaluation samples, the aggregation rule, the input representation, or the hyperparameters) account for it.

This study addresses that gap for XGBoost and LR on the UCI Adult dataset, using bootstrap resampling of the training data as a common source of variation and three additional models as a check. Four research questions guide the analysis:

**RQ1.** How reproducible are global SHAP rankings within XGBoost and within LR under resampling of the training data?

**RQ2.** To what extent do the rankings of the two models agree, and is cross-model agreement lower than within-model agreement?

**RQ3.** Which variables show the largest cross-model rank displacement?

**RQ4.** Which pipeline components, if any, account for the difference between within-model and cross-model agreement?

The study makes four empirical contributions: (C1) a comparison of within-model reproducibility for a stochastic and a deterministic learner under a common source of variation; (C2) paired tests of the difference between within-model and cross-model agreement, reported separately for rank correlation and top-k overlap; (C3) variable-level rank displacements with confidence intervals; and (C4) a one-factor-at-a-time ablation of the pipeline components that could drive the divergence. The study proposes neither a new SHAP algorithm nor a new stability metric, does not claim to be the first comparison of SHAP rankings across models, and its findings are specific to the dataset and configurations examined.

# 2. METHOD

## 2.1. Research Design

This study uses a controlled empirical design to compare global SHAP feature rankings within and across predictive models for binary tabular classification. Three quantities are distinguished: the within-model reproducibility of rankings, the agreement between the rankings of different models, and the rank displacement of individual variables. A one-factor-at-a-time ablation (Section 2.10) examines which pipeline components influence these quantities. The analysis is conditional on the dataset: variation arises from resampling of the training data and from the explanation procedure, not from sampling new populations.

Two sources of training variation are used. In the primary experiment, $B = 30$ bootstrap samples of the training partition are drawn with replacement (seeds 10,000 to 10029), and every model is refitted and re-explained on each sample. This provides a comparable source of variation for all models, including LR, whose lbfgs solution is deterministic for fixed data. As a replication of seed-based protocols, each model is also trained on the full training partition with five random seeds (11, 22, 33, 44, and 55); under this protocol LR produces identical models, so its reproducibility is trivially perfect and is reported only for completeness.

Figure 1 summarizes the research design in four stages. In the data stage, the Adult dataset is preprocessed into a dense one-hot representation, split into training and test partitions with a group-aware procedure, and fixed evaluation and background samples are drawn (Sections 2.3–2.5). In the explanation stage, the models are trained under bootstrap resampling of the training data, explained with SHAP, and the attributions are aggregated into global importance scores (Sections 2.6–2.8). In the evaluation stage, within-model reproducibility, cross-model agreement, and rank displacement are computed and compared with paired inference (Sections 2.8–2.9). In the robustness stage, a one-factor-at-a-time ablation examines which pipeline components affect the results (Section 2.10). Components shaded green in Figure 1 correspond to the contributions listed in Section 1 (C1–C4); the remaining components are standard procedures adopted from prior work.

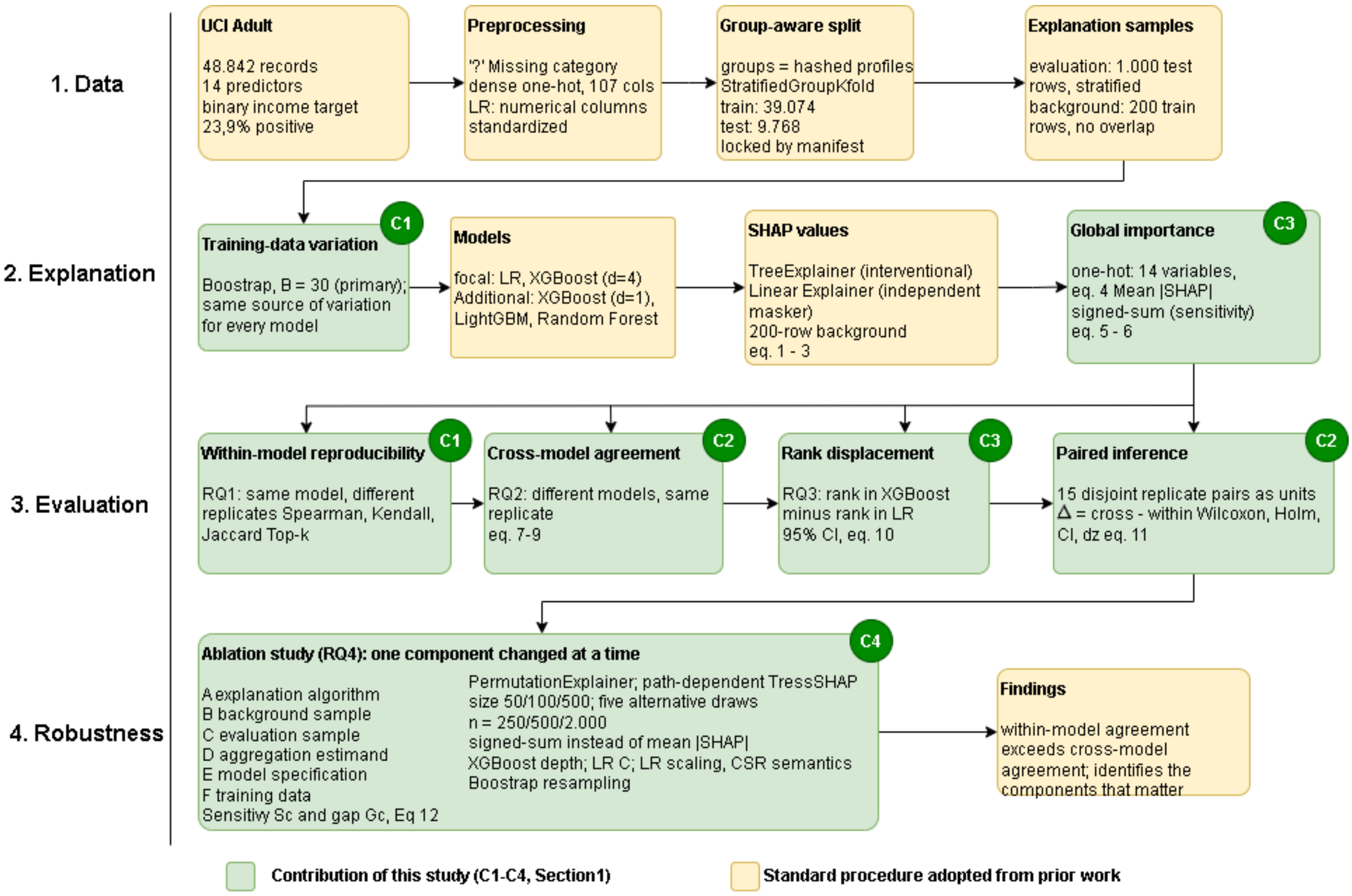

Figure 1. Research design. Green-shaded components mark the contributions of this study: C1, within-model reproducibility under a common source of training variation; C2, paired comparison of within-model and cross-model agreement; C3, variable-level aggregation and rank displacement with uncertainty; C4, one-factor-at-a-time ablation of pipeline components. Equation numbers refer to Section 2.

## 2.2. SHAP Feature Attribution

SHAP attributes a prediction to the input features through Shapley values [1]. For a model f with feature set F of size p, the SHAP value of feature j for an observation x is given by Equation (1):

$$\phi_j(f, \mathbf{x}) = \sum_{S \subseteq F \setminus \{j\}} \frac{|S|!\,(p - |S| - 1)!}{p!} [v(S \cup \{j\}) - v(S)] \tag{1}$$

where v(S) is the value function, that is, the expected model output when only the features in coalition S are known. The attributions satisfy local accuracy (additivity):

$$f(\mathbf{x}_i) = \phi_0 + \sum_{j=1}^{p} \phi_{ij} \tag{2}$$

where $\varphi 0$ is the expected model output over the background distribution and $\varphi ij$ is the attribution of feature j for observation i. This study uses the interventional formulation, in which the features outside a coalition S are replaced by the values of background observations $z \in Z$, as shown in Equation (3):

$$v(S) = \frac{1}{|Z|} \sum_{\mathbf{z} \in Z} f(\mathbf{x}_S, \mathbf{z}_{\bar{S}})$$

(3)

Equation (3) makes explicit that SHAP values depend on the background sample, which motivates the background ablation in Section 2.10. Because of Equation (2), summing the attributions of several columns preserves additivity: the summed values still add up to the model output. This sum is the standard aggregation for one-hot encoded variables (Section 2.5); it is not the Shapley value of the variable treated as a single player.

## 2.3. Dataset

The UCI Adult (Census Income) dataset [17] was obtained as the combination of the original adult.data and adult.test files, giving 48,842 records with 14 predictors and a binary income target (<=50K = 0, >50K = 1; 23.9% positive). The predictors comprise six numerical variables (age, fnlwgt, education-num, capital-gain, capital-loss, and hours-per-week) and eight categorical variables (workclass, education, marital-status, occupation, relationship, race, sex, and native-country). Missing values, coded as '?' in the source files, occur only in workclass (2,799 records), occupation (2,809), and native-country (857) and were encoded as an explicit Missing category. The trailing period in the labels of adult.test was removed. Five groups of records with identical predictor values but conflicting labels were retained without modification.

## 2.4. Data Split and Sample Selection

Because the dataset contains records with identical predictor values (111 records in duplicated profiles), a purely random split could place identical records in both partitions and make test performance optimistic. A group-aware split was therefore used. Each record received a group identifier computed as a hash of its 14 predictor values, excluding the target, so that all records with an identical profile share one group (48,785 groups in total). StratifiedGroupKFold with five folds, shuffling, and random_state = 2026 was applied, and the first fold was used as the test partition. This produced 39,074 training and 9,768 test observations, with no group shared between the partitions and with an identical positive rate of 23.9% in both.

SHAP values were computed for a fixed evaluation sample of 1,000 test observations, drawn by stratified sampling on the outcome (random_state = 2026), so that its class balance (23.9% positive) matches that of the test partition. The background sample consisted of 200 training observations drawn uniformly without replacement (random_state = 2026). Because the background is drawn from the training partition and the evaluation sample from the test partition, the two never overlap. The same evaluation and background observations were used for all models and replicates, so that differences between rankings do not arise from explaining different rows. The sensitivity of the results to these choices (background sizes of 50 to 500, five alternative background draws, and evaluation samples of 250 to 2,000) is examined in the ablation study.

## 2.5. Preprocessing and Input Representation

Categorical variables were one-hot encoded using the categories observed in the training partition, which gives a matrix of 107 columns (six numerical columns and 101 indicator columns). A category that appears only in the test partition (one cell in this dataset) is represented by all-zero indicators. For LR, the six numerical columns were standardized with the mean and standard deviation of the training data, and the indicator columns were left as 0/1 values. The tree-based models used the unscaled matrix. All transformations were estimated on training data only.

The encoded matrix is passed to all models and explainers as a dense array rather than in compressed sparse row (CSR) format, for three reasons. First, XGBoost interprets an entry that is not stored in a sparse matrix as missing rather than as zero. With CSR input, structural zeros such as capital-

gain = 0 or an inactive indicator are therefore routed along the default branch learned for missing values, so the meaning of a zero depends on the storage format. A dense matrix keeps observed zeros as zeros, so that the same encoded value has the same meaning for every model. Second, the SHAP explainers used here (the Independent masker, LinearExplainer, and PermutationExplainer) operate on dense arrays; using one dense representation for training and explanation avoids conversions in which implicit entries could be filled differently from how the model saw them during training. Third, the dataset is small enough that a dense representation is inexpensive (48,842 × 107 double-precision values, approximately 42 MB), so sparse storage offers no practical advantage. The ablation study includes a variant in which XGBoost is trained and explained with all zero entries treated as missing, reproducing CSR semantics; it produced the same ranking as the dense representation, indicating that the choice does not affect the results provided that training and explanation use the same representation.

One-hot encoding was preferred over ordinal, target, or native categorical encodings because it yields an identical and interpretable feature space for both model families, which is required for a feature-wise comparison of attributions; it introduces no target information into the predictors; and it is supported by all explainers used. Because SHAP values are additive, the attributions of the indicator columns of a categorical variable G can be summed to obtain a variable-level attribution:

$$\phi_{i,G} = \sum_{j \in G} \phi_{ij}$$

(4)

Rankings over the 14 original variables obtained with Equation (4) are the primary level of analysis, because rankings over individual indicator columns are dominated by rare categories with near-zero attributions and many ties. Rankings over the 107 one-hot columns are reported as a secondary analysis.

## 2.6. Predictive Models

XGBoost was configured with objective = 'binary:logistic', n_estimators = 500, max_depth = 4, learning_rate = 0.05, subsample = 0.8, colsample_bytree = 0.8, min_child_weight = 1, reg_lambda = 1, and tree_method = 'hist'. LR used an L2 penalty with C = 1.0, the lbfgs solver, max_iter = 5000, and tol = 0.0001. To examine whether the findings are specific to this pair, three additional models were trained on the same data: an additive XGBoost model with max_depth = 1 (1,500 trees), which captures non-linear main effects but no interactions; LightGBM (300 trees, 31 leaves, learning_rate = 0.05, subsample = 0.8, colsample_bytree = 0.8); and a Random Forest (150 trees, max_depth = 8, min_samples_leaf = 5, max_features = 'sqrt'). Hyperparameters were fixed in advance, following common settings for tabular data, and were not tuned. Because the study concerns the stability of explanations rather than maximal accuracy, a fixed configuration keeps the compared pipelines transparent; the sensitivity of the results to the main capacity and regularization parameters is examined in the ablation study (Section 2.10). Within the bootstrap experiment, replicate b used random seed 100 + b.

## 2.7. SHAP Explanation Generation

For the tree-based models, SHAP values were computed with TreeExplainer using interventional feature perturbation and the raw model output. For LR, LinearExplainer with an Independent masker was used on the decision-function scale. In both cases the interventional value function of Equation (3) was evaluated with an explicit masker containing all 200 background observations, because the default masker would otherwise subsample the background to 100 rows. Attributions are on the log-odds scale for XGBoost, LightGBM, and LR and on the probability scale for the Random Forest; because all agreement measures are computed on ranks, this difference in scale does not affect the comparisons.

## 2.8. Global Importance, Rankings, and Agreement Metrics

For n evaluation observations, the primary global importance of feature or variable j is the mean absolute SHAP value; the signed-sum estimand, which aggregates signed attributions before taking the absolute value, is reported as a sensitivity analysis; both are defined in Equation (5):

$$I_j^{\text{abs}} = \frac{1}{n}\sum_{i=1}^{n}\left|\phi_{ij}\right|, \qquad I_j^{\text{sgn}} = \left|\frac{1}{n}\sum_{i=1}^{n}\phi_{ij}\right|$$

(5)

For a linear model explained with an Independent masker, the attribution $\varphi_{ij}$ equals the coefficient $\beta_j$ multiplied by the difference between $x_{ij}$ and the background mean of feature j, which is the additive-model case of Shapley values [30], so the signed-sum estimand reduces to

$$I_j^{\text{sgn}} = \left|\beta_j\left(\bar{x}_j^{\text{eval}} - \bar{x}_j^{\text{bg}}\right)\right|$$

(6)

where the two terms in parentheses are the means of feature j in the evaluation and background samples. Equation (6) shows that the signed-sum estimand reflects the difference between these sample means, weighted by the coefficient, rather than the overall magnitude of a feature's contribution, and therefore depends on which background and evaluation observations are drawn. This is the main reason why mean |SHAP| is used as the primary estimand.

Features are ranked in descending order of importance, with average ranks assigned to ties. Agreement between two rankings over m items is measured with Spearman's correlation (Equation (7)), Kendall's tau-b (Equation (8)), and the Top-k Jaccard similarity (Equation (9)). With rank differences $d_j$, Spearman's correlation is

$$\rho = 1 - \frac{6\sum_{j=1}^{m} d_j^2}{m(m^2 - 1)}$$

(7)

When ties are present, $\rho$ is computed as the Pearson correlation between average ranks. Kendall's tau-b is

$$\tau_b = \frac{n_c - n_d}{\sqrt{(n_0 - n_1)(n_0 - n_2)}}$$

(8)

where $n_c$ and $n_d$ are the numbers of concordant and discordant pairs, $n_0 = m(m - 1)/2$, and $n_1$ and $n_2$ are the numbers of tied pairs in the first and second rankings. The Top-k Jaccard similarity is

$$J_k = \frac{|T_k \cap T'_k|}{|T_k \cup T'_k|}, \qquad T_k = \{j : r_j \leq k\}$$

(9)

where $T_k$ and $T'_k$ are the sets of features whose average rank is at most k in the two rankings, so that ties at the boundary are included. Spearman and Kendall describe agreement over the whole ranking, whereas Jaccard describes agreement among the most important features. Pearson correlation between importance scores is reported only as an exploratory measure of magnitude association.

## 2.9. Rank Displacement and Statistical Analysis

The rank displacement of feature j between the two focal models is defined in Equation (10):

$$\Delta_j = r_j^{\mathrm{XGB}} - r_j^{\mathrm{LR}} \tag{10}$$

where $r_j$ denotes the rank of feature j in a replicate; negative values indicate that the feature is ranked higher (more important) by XGBoost. Displacements were averaged over replicates, and 95% confidence intervals were obtained with 5,000 bootstrap resamples of the replicates.

To compare within-model and cross-model agreement, the 30 bootstrap replicates were grouped into 15 disjoint pairs, which serve as independent units u. Within-model agreement of a model is computed between the two replicates of a unit, and cross-model agreement is averaged over the two replicates. Each unit then yields the paired contrast

$$D_u = a_u^{\mathrm{cross}} - \frac{1}{2}\left(a_u^{\mathrm{XGB}} + a_u^{\mathrm{LR}}\right), \qquad d_z = \frac{\bar{D}}{s_D} \tag{11}$$

where a denotes an agreement metric computed on unit u, $\bar{D}$ and $s_D$ are the mean and standard deviation of $D_u$ across units, and $d_z$ is the standardized paired effect size. The mean contrast was tested with the exact Wilcoxon signed-rank test, with Holm correction across the four primary metrics, and its 95% confidence interval was obtained with 10,000 bootstrap resamples of the units. Predictive performance was summarized with ROC-AUC, average precision, accuracy, F1-score (threshold 0.5), and the Brier score, reported as mean ± standard deviation across replicates.

## 2.10. Ablation Design

A one-factor-at-a-time ablation study was conducted to identify which pipeline components drive the observed agreement and disagreement. The reference configuration comprised XGBoost and LR trained on the full training partition (seed 11), TreeExplainer with interventional perturbation and LinearExplainer with an Independent masker, 200 background and 1,000 evaluation observations, mean |SHAP| aggregation, and rankings over the 14 original variables. Each ablation changed exactly one component while all others were kept at their reference values.

Six components were ablated: (A) the explanation algorithm, using the model-agnostic PermutationExplainer for both models on 200 evaluation rows and path-dependent TreeSHAP for XGBoost; (B) the background sample, using sizes of 50, 100, and 500 and five alternative random draws of 200 observations; (C) the evaluation sample, using new stratified draws of 250, 500, and 2,000 test observations; (D) the aggregation estimand, replacing mean |SHAP| with the signed-sum estimand; (E) the model specification, using XGBoost max_depth values of 1, 2, and 6, LR regularization strengths C of 0.01, 0.1, and 100, LR without standardization of numerical inputs, and XGBoost trained and explained with all zero entries treated as missing; and (F) the training data, using the bootstrap experiment.

Two quantities were computed for each ablation c. The component sensitivity $S_c$ is the Spearman correlation between the ranking obtained under the ablation and the reference ranking of the same model, and the gap $G_c$ is the difference between within-model agreement under training-data resampling and the XGBoost–LR agreement under the ablation, as given in Equation (12):

$$S_c = \rho\left(\mathbf{r}^{(c)}, \mathbf{r}^{\mathrm{ref}}\right), \qquad G_c = \rho^{\mathrm{within}} - \rho_{(c)}^{\mathrm{cross}} \tag{12}$$

In Equation (12), ρ^within is the mean within-model agreement of XGBoost and LR under training-data resampling, ρ^within = ½(ρ^within_XGB + ρ^within_LR), which is the same for every ablation. Values of Sc close to one indicate that the component has little influence on the explanation, and a component that explains the cross-model divergence would reduce Gc towards zero. Uncertainty was quantified with a percentile bootstrap over evaluation rows (300 resamples, paired when the ablated and reference explanations share the same rows); for the five background draws the range across draws is reported.

### 2.11. Implementation and Reproducibility

All experiments were run in a single notebook on Kaggle with Python 3.13, NumPy 2.1, pandas 2.3, SHAP 0.54.1, XGBoost 3.4.1, and LightGBM 4.6.0; all values reported in this article come from this run. The notebook records the package versions and configuration, stores every bootstrap replicate as a checkpoint, verifies that evaluation observations do not occur in the training partition, and writes all tables and figures reported in this article from the stored results. Because the shuffling performed by StratifiedGroupKFold differs between scikit-learn versions (versions up to 1.7 and from 1.8 onwards produce different partitions for the same random_state), the exact training/test assignment and the evaluation and background indices are distributed with the code as a manifest file, which the notebook reads when available; this makes the partition and samples identical across software environments. To verify portability, the notebook was executed a second time in an independent environment (scikit-learn 1.9.1, NumPy 2.5, pandas 3.0) with the same manifest; predictive performance and the within-model and cross-model agreement values differed by at most 0.002, the mean rank displacements by at most 0.04, and the ablation values by at most 0.02, except for LR without standardization, whose unregularized fit is numerically ill-conditioned.

## 3. RESULTS

### 3.1. Predictive Performance

Table 1 and Figure 2 summarize predictive performance over the 30 bootstrap replicates. XGBoost (ROC-AUC 0.924 ± 0.001) and LightGBM (0.925) achieved the highest discrimination, followed by the additive XGBoost model (0.914), LR (0.903), and the Random Forest (0.901). Variation across replicates was small for all models (standard deviation ≤ 0.001 for ROC-AUC). All models thus reached comparable, although not identical, levels of performance, so the explanation comparisons that follow concern models of broadly similar predictive quality.

Table 1. Predictive performance on the test partition (mean ± standard deviation over 30 bootstrap replicates of the training data).

| Model | ROC-AUC | Average precision | Accuracy | F1-score | Brier score |
| --- | --- | --- | --- | --- | --- |
| Logistic Regression | 0.903 ± 0.000 | 0.752 ± 0.001 | 0.847 ± 0.001 | 0.649 ± 0.003 | 0.105 ± 0.000 |
| XGBoost (depth 4) | 0.924 ± 0.001 | 0.819 ± 0.001 | 0.868 ± 0.001 | 0.699 ± 0.003 | 0.091 ± 0.000 |
| XGBoost (depth 1) | 0.914 ± 0.000 | 0.796 ± 0.001 | 0.857 ± 0.001 | 0.664 ± 0.003 | 0.096 ± 0.000 |
| LightGBM | 0.925 ± 0.001 | 0.820 ± 0.001 | 0.868 ± 0.001 | 0.702 ± 0.003 | 0.091 ± 0.000 |
| Random Forest | 0.901 ± 0.001 | 0.763 ± 0.003 | 0.847 ± 0.001 | 0.609 ± 0.004 | 0.109 ± 0.000 |

Table 1 is read row by row: each row is one model and each column one performance measure, averaged over the 30 bootstrap replicates. The standard deviations are very small (at most 0.001 for ROC-AUC), so performance hardly changes between replicates. The boosting models perform best, but all five models lie within 0.023 ROC-AUC of each other; differences in their explanations therefore cannot be attributed to one model being clearly poorer than the others.

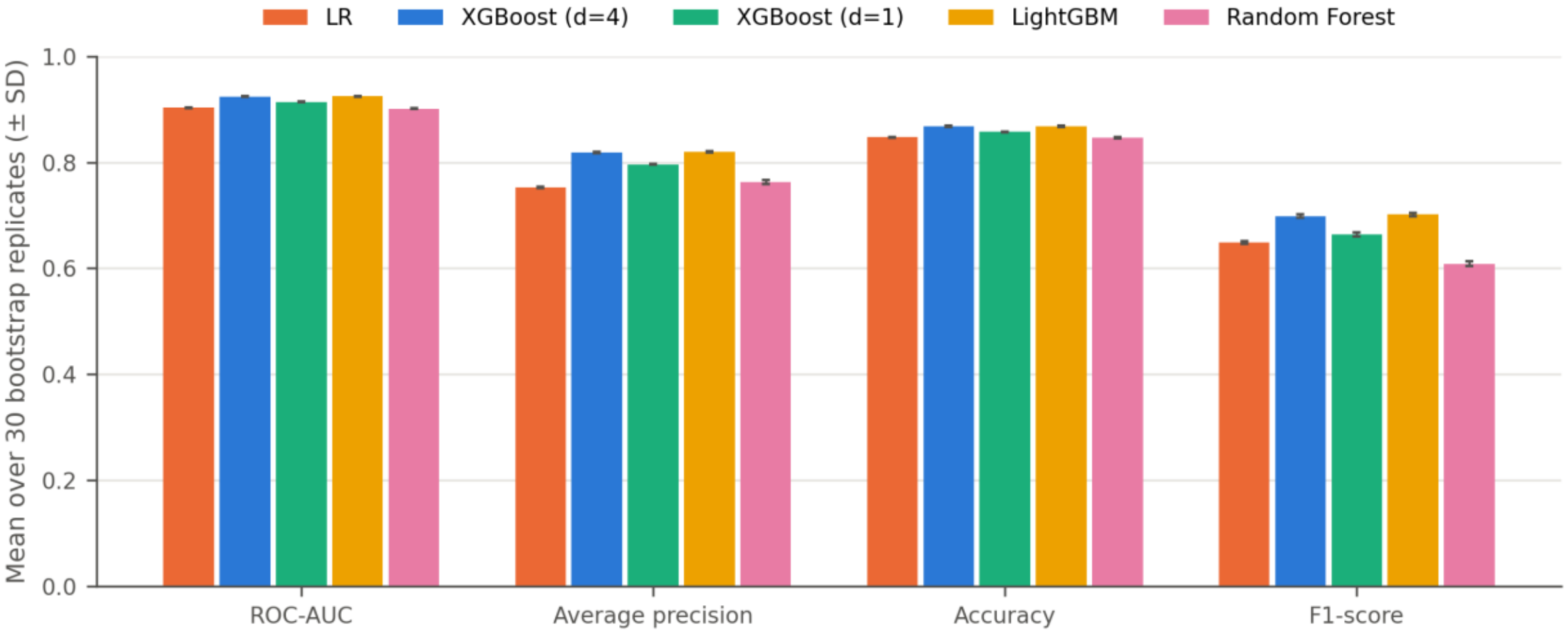

Figure 2. Predictive performance of the five models; error bars show the standard deviation over 30 bootstrap replicates.

Figure 2 shows Table 1 graphically. For ROC-AUC, average precision, and accuracy the bars of the five models have almost the same height. The largest difference appears for the F1-score, where the Random Forest (0.609) is clearly below XGBoost (0.699) and LightGBM (0.702).

## 3.2. Global SHAP Importance

Table 2 and Figure 3 report global importance at the level of the 14 original variables. Both models ranked marital-status first (mean |SHAP| 1.008 for XGBoost and 1.243 for LR). The next positions differed. XGBoost ranked age second (0.767), followed by capital-gain, education-num, and occupation, whereas LR ranked capital-gain second (0.629), followed by education-num, occupation, and relationship, and placed age at an average rank of 6.9. Four of the five most important variables were shared by the two models. Mean |SHAP| describes the magnitude of attributions and does not indicate direction or causal effect.

Table 2. Global importance of the 14 original variables (mean |SHAP|, log-odds scale) and mean rank over 30 bootstrap replicates. Intervals for importance are the 2.5th and 97.5th percentiles across replicates; Δ = rank in XGBoost − rank in LR, with a 95% bootstrap confidence interval.

| Variable | XGBoost mean \|SHAP\| [95% interval] | XGBoost rank | LR mean \|SHAP\| [95% interval] | LR rank | Rank displacement Δ [95% CI] |
| --- | --- | --- | --- | --- | --- |
| marital-status | 1.008 [0.921, 1.111] | 1.0 | 1.243 [1.045, 1.401] | 1.0 | +0.00 [+0.00, +0.00] |
| age | 0.767 [0.708, 0.834] | 2.0 | 0.285 [0.254, 0.310] | 6.9 | -4.87 [-4.97, -4.73] |
| capital-gain | 0.502 [0.485, 0.526] | 3.0 | 0.629 [0.594, 0.659] | 2.0 | +0.97 [+0.90, +1.00] |
| education-num | 0.442 [0.411, 0.479] | 4.0 | 0.518 [0.471, 0.581] | 3.0 | +1.00 [+0.90, +1.10] |
| occupation | 0.370 [0.340, 0.420] | 5.2 | 0.453 [0.420, 0.491] | 4.0 | +1.20 [+1.03, +1.37] |
| hours-per-week | 0.350 [0.317, 0.384] | 5.8 | 0.224 [0.207, 0.242] | 8.0 | -2.20 [-2.33, -2.07] |
| relationship | 0.243 [0.159, 0.298] | 7.0 | 0.359 [0.279, 0.447] | 5.3 | +1.70 [+1.43, +1.97] |
| sex | 0.153 [0.111, 0.181] | 8.2 | 0.324 [0.269, 0.379] | 5.8 | +2.43 [+2.23, +2.63] |
| capital-loss | 0.139 [0.125, 0.156] | 8.8 | 0.145 [0.131, 0.158] | 9.3 | -0.50 [-0.70, -0.30] |
| fnlwgt | 0.101 [0.081, 0.119] | 10.1 | 0.057 [0.038, 0.075] | 13.8 | -3.67 [-3.87, -3.43] |
| race | 0.081 [0.057, 0.107] | 11.2 | 0.080 [0.060, 0.115] | 12.5 | -1.30 [-1.60, -0.97] |
| workclass | 0.071 [0.056, 0.083] | 11.7 | 0.135 [0.111, 0.163] | 9.7 | +1.97 [+1.77, +2.17] |
| native-country | 0.042 [0.028, 0.057] | 13.2 | 0.085 [0.063, 0.105] | 12.0 | +1.23 [+0.93, +1.50] |
| education | 0.032 [0.020, 0.045] | 13.8 | 0.093 [0.065, 0.130] | 11.7 | +2.03 [+1.70, +2.37] |

Table 2 lists the 14 variables in the order of their XGBoost importance. For each model, it gives the mean |SHAP| value with its 95% interval and the mean rank; the last column gives the rank difference between the two models, where a negative value means that XGBoost ranks the variable higher than LR. Both models agree on the most important variable (marital-status), but they differ in the positions that follow, most clearly for age (rank 2.0 in XGBoost versus 6.9 in LR).

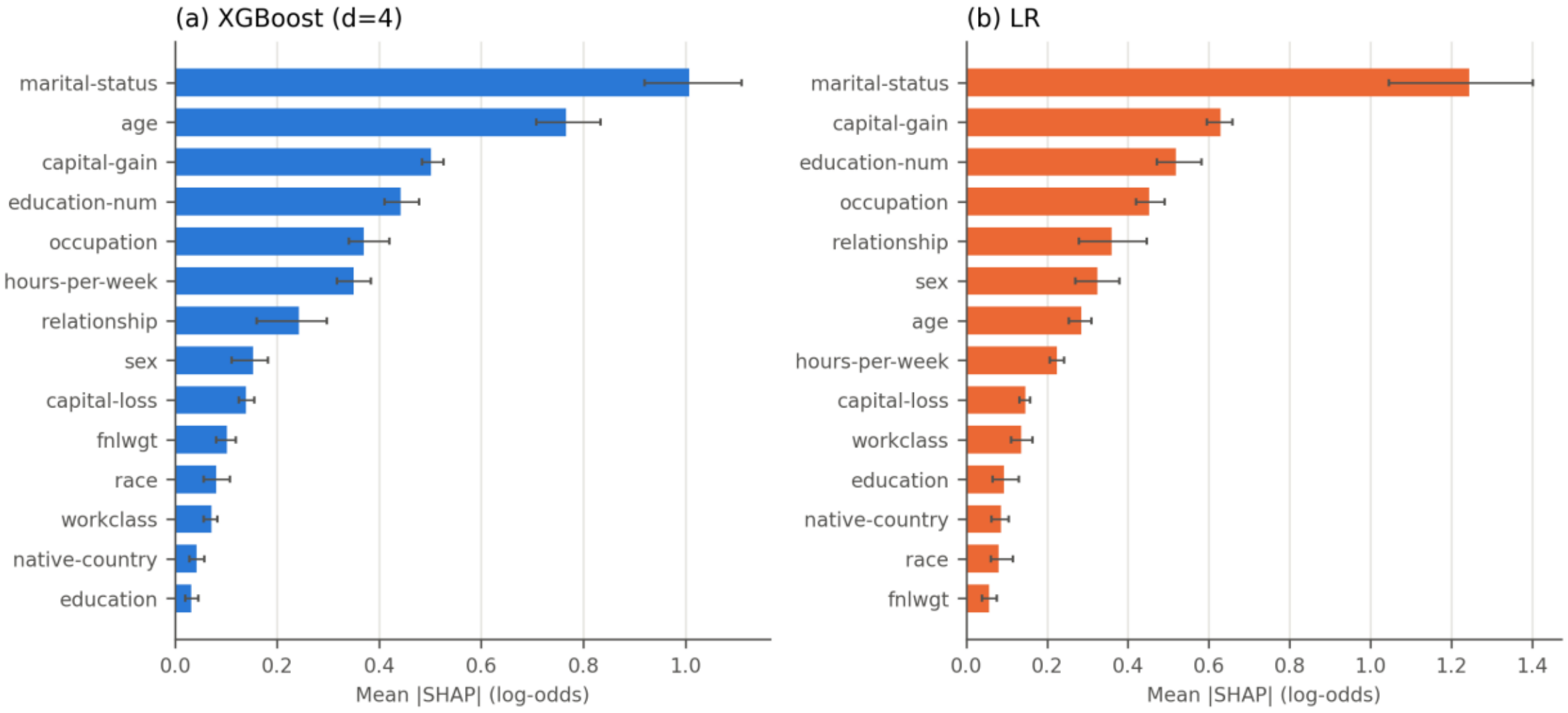

Figure 3. Global mean |SHAP| of the 14 original variables for (a) XGBoost and (b) LR. Bars show the mean and lines the 2.5th–97.5th percentile interval across bootstrap replicates.

Figure 3 compares the two importance profiles. XGBoost spreads importance over several variables, with age (0.767) close behind marital-status (1.008), whereas LR assigns marital-status (1.243) a clearly larger value than any other variable, followed by capital-gain (0.629). The short interval lines show that both profiles are stable across bootstrap replicates.

## 3.3. Within-Model and Cross-Model Agreement

Table 3 and Figure 4 compare within-model and cross-model agreement. At the level of the 14 variables, rankings were highly reproducible within XGBoost (Spearman 0.990 (95% CI 0.987–0.994)) and within LR (0.980 (95% CI 0.974–0.985)), whereas the agreement between the two models was lower (0.845 (95% CI 0.841–0.849)). The same pattern was observed for Kendall tau-b (0.956 and 0.922 within, 0.690 across) and for the Top-5 Jaccard similarity (0.867 and 0.867 within, 0.619 across). The Top-10 Jaccard similarity was less informative at this level, because two Top-10 sets drawn from 14 variables must share at least six variables.

At the level of the 107 one-hot columns, the difference in overall rank correlation was smaller (within 0.938 and 0.941, across 0.919), but the top features differed clearly: the Top-5 sets were identical within each model (Jaccard 1.000) but shared only 0.429 across models. Under the seed-only protocol with fixed training data, the pattern was the same (variable level: within XGBoost 0.996, within LR 1.000 by construction, across 0.854).

Table 3. Within-model and cross-model agreement of global SHAP rankings under training-data resampling (mean over 15 independent units, 95% bootstrap confidence interval).

| Level | Comparison | Spearman $\rho$ | Kendall $\tau$-b | Jaccard Top-5 | Jaccard Top-10 |
| --- | --- | --- | --- | --- | --- |
| 14 variables | Within XGBoost | 0.990 [0.987, 0.994] | 0.956 [0.941, 0.969] | 0.867 [0.778, 0.956] | 0.964 [0.927, 1.000] |
| 14 variables | Within LR | 0.980 [0.974, 0.985] | 0.922 [0.905, 0.938] | 0.867 [0.778, 0.956] | 1.000 [1.000, 1.000] |
| 14 variables | XGBoost vs LR | 0.845 [0.841, 0.849] | 0.690 [0.681, 0.700] | 0.619 [0.587, 0.651] | 0.818 [0.818, 0.818] |
| 107 one-hot columns | Within XGBoost | 0.938 [0.932, 0.944] | 0.820 [0.810, 0.830] | 1.000 [1.000, 1.000] | 0.765 [0.695, 0.834] |
| 107 one-hot columns | Within LR | 0.941 [0.934, 0.948] | 0.827 [0.819, 0.837] | 1.000 [1.000, 1.000] | 0.822 [0.778, 0.867] |
| 107 one-hot columns | XGBoost vs LR | 0.919 [0.915, 0.923] | 0.777 [0.773, 0.783] | 0.429 [0.429, 0.429] | 0.609 [0.579, 0.637] |

Table 3 is the central result for RQ1 and RQ2. In each block, the first two rows give within-model agreement and the third row gives cross-model agreement. At the variable level, every metric is lower in the cross-model row, and the confidence intervals do not overlap; for Spearman, for example, cross-model agreement is 0.845 [0.841, 0.849] against 0.980 [0.974, 0.985] within LR.

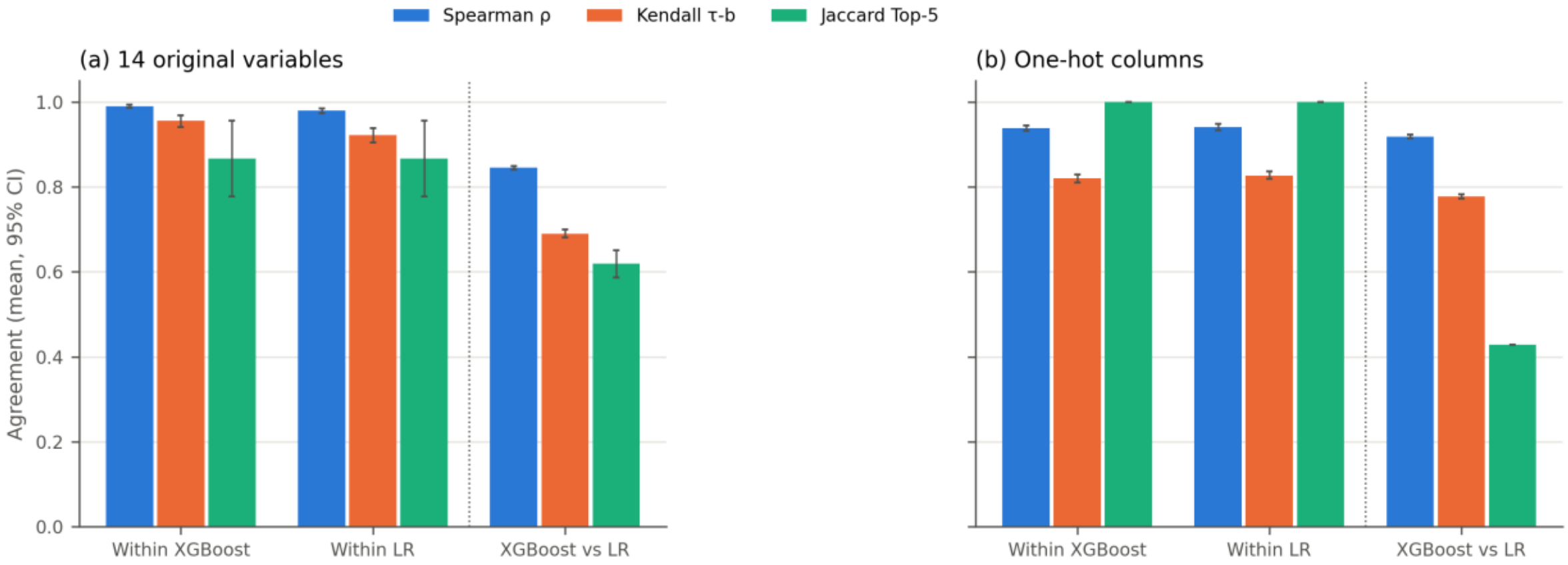

Figure 4. Within-model and cross-model agreement for (a) the 14 original variables and (b) the 107 one-hot columns. Error bars show 95% bootstrap confidence intervals.

Figure 4 presents Table 3 graphically. In panel (a), the third group of bars (XGBoost vs LR) is clearly lower than the two within-model groups for all three metrics. In panel (b), the drop is small for Spearman and Kendall but large for the Top-5 Jaccard similarity: the models agree on the overall ordering of the many one-hot columns, but not on which columns are at the top.

## 3.4. Paired Comparison of Within-Model and Cross-Model Agreement

Table 4 reports the paired contrasts. At the variable level, cross-model agreement was lower than the mean within-model agreement for all four metrics; for Spearman, the mean difference was -0.140 (95% CI -0.145 to -0.135; dz = -14.20). With 15 units, the exact Wilcoxon test reaches its smallest attainable p-value when all units show a difference in the same direction, which was the case for all primary metrics (Holm-adjusted $p < 0.001$). At the one-hot level the differences were also consistent in sign, but small for the rank correlations (Spearman -0.021) and large for the Top-5 overlap (-0.571). Because the units are resamples of a single dataset, these tests describe variation due to training-data resampling rather than variation across populations.

Table 4. Paired contrast D = cross-model agreement − mean within-model agreement over 15 independent units (Equation (11)). dz is the standardized paired effect size (not defined when Δ is constant across units); p-values are from the exact Wilcoxon signed-rank test with Holm correction across the four metrics of each level.

| Level | Metric | Within XGBoost | Within LR | Cross-model | D [95% CI] | dz | p (Holm) |
|---|---|---|---|---|---|---|---|
| 14 variables | Spearman ρ | 0.990 | 0.980 | 0.845 | -0.140 [-0.145, -0.135] | -14.20 | < 0.001 |
| 14 variables | Kendall τ-b | 0.956 | 0.922 | 0.690 | -0.249 [-0.264, -0.236] | -8.78 | < 0.001 |
| 14 variables | Jaccard Top-5 | 0.867 | 0.867 | 0.619 | -0.248 [-0.289, -0.205] | -2.90 | < 0.001 |
| 14 variables | Jaccard Top-10 | 0.964 | 1.000 | 0.818 | -0.164 [-0.182, -0.145] | -4.35 | < 0.001 |
| 107 one-hot columns | Spearman ρ | 0.938 | 0.941 | 0.919 | -0.021 [-0.025, -0.016] | -2.11 | < 0.001 |
| 107 one-hot columns | Kendall τ-b | 0.820 | 0.827 | 0.777 | -0.046 [-0.053, -0.040] | -3.32 | < 0.001 |
| 107 one-hot columns | Jaccard Top-5 | 1.000 | 1.000 | 0.429 | -0.571 [-0.571, -0.571] | – | < 0.001 |
| 107 one-hot columns | Jaccard Top-10 | 0.765 | 0.822 | 0.609 | -0.185 [-0.220, -0.152] | -2.68 | < 0.001 |

Table 4 tests whether the drop in Table 3 is systematic. Each row gives the mean within-model agreement of both models, the cross-model agreement, and their paired difference. All differences are negative and their confidence intervals exclude zero, so cross-model agreement was lower than within-model agreement in each of the 15 independent units. The effect sizes are very large at the variable level ($dz = -14.2$ for Spearman).

## 3.5. Agreement Across Additional Models

Figure 5 extends the comparison to the additional models. Within-model agreement ranged from 0.980 to 0.991 across the five models. The tree-based boosting models agreed closely with each other (XGBoost–LightGBM 0.989, XGBoost depth 4–depth 1 0.983), whereas their agreement with LR was lower (0.824–0.857), and the Random Forest differed from both LR (0.867) and the boosting models (0.763–0.772). Lower agreement between different model families is therefore not specific to the XGBoost–LR pair in this dataset. The additive depth-1 model agreed slightly more with LR than the depth-4 model ($\Delta$ Spearman +0.012, 95% CI 0.006 to 0.018), suggesting that feature interactions account for only a small part of the divergence.

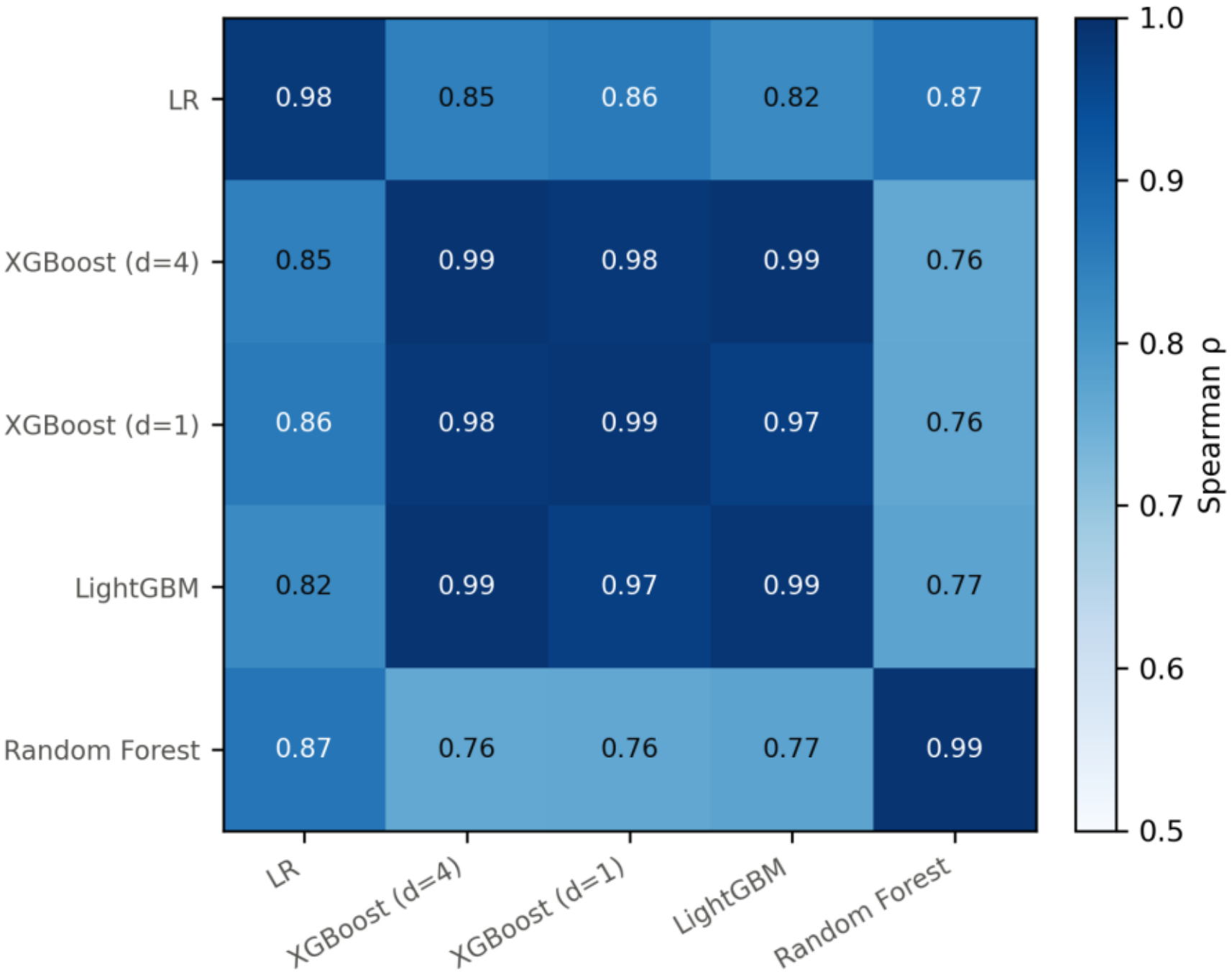

Figure 5. Mean Spearman correlation between the global SHAP rankings (14 variables) of all model pairs under training-data resampling; the diagonal shows within-model agreement.

Figure 5 is read like a correlation table: each cell gives the agreement between the models in its row and column, and the diagonal gives within-model agreement. The darkest cells lie on the diagonal and among the three boosting models, whereas the cells involving LR or the Random Forest are lighter. Models from the same family therefore produce similar rankings, while models from different families do not.

## 3.6. Variable-Level Rank Displacement

Figure 6 and the last column of Table 2 show the rank displacement of each variable. The largest displacement concerned age ($\Delta = -4.87$, 95% CI -4.97 to -4.73), which XGBoost ranked second and LR placed at an average rank of 6.9, followed by fnlwgt (-3.67), sex (+2.43), and hours-per-week (-2.20). The variables ranked higher by XGBoost included three of the six numerical variables (age, fnlwgt, and hours-per-week), whereas LR ranked several categorical variables higher (sex, education, workclass, and relationship). For 13 of the 14 variables the confidence interval excluded zero, but apart from age and fnlwgt the displacements were at most about two positions. These displacements describe relative orderings within the evaluated pipelines and do not indicate which model is correct.

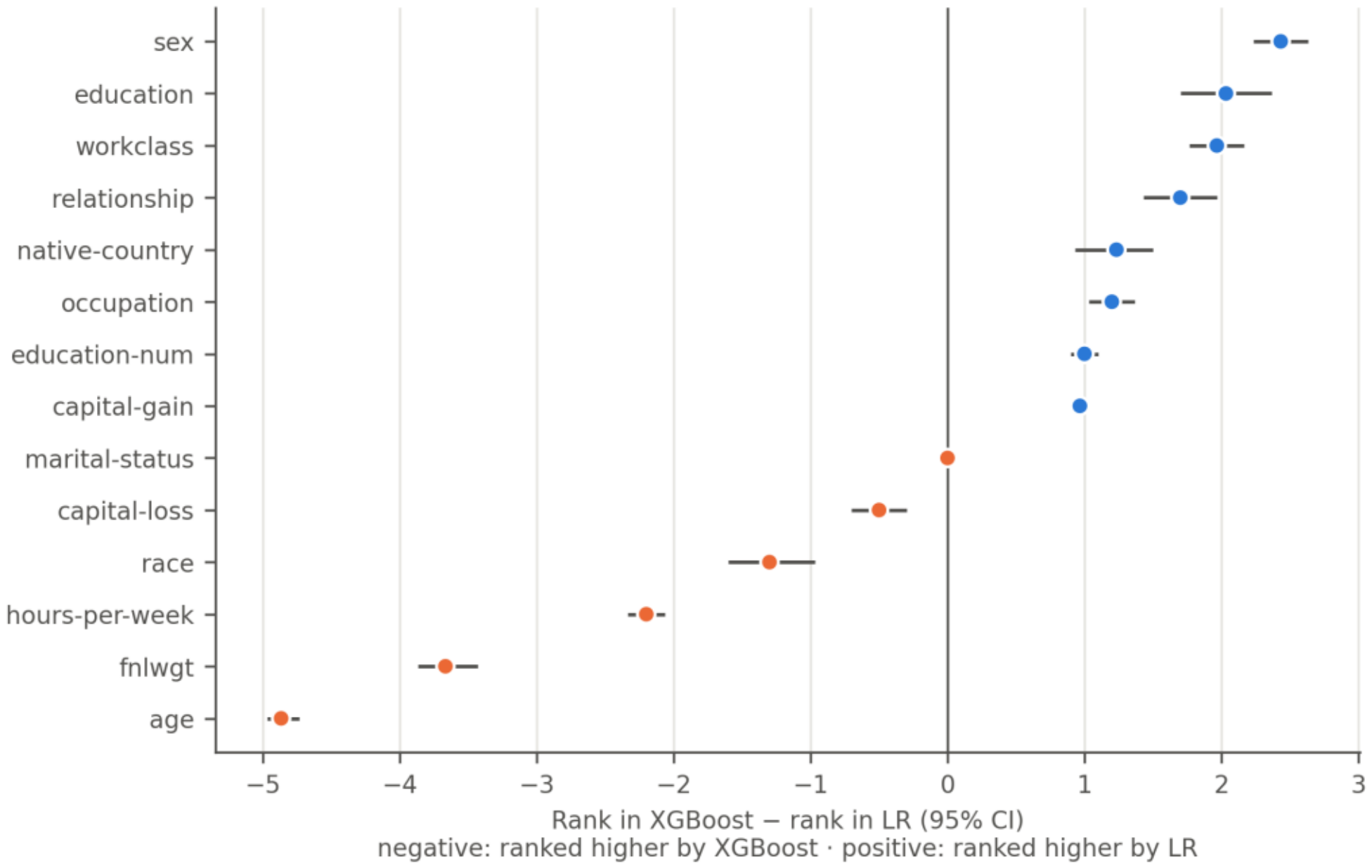

Figure 6. Rank displacement (rank in XGBoost − rank in LR) of the 14 original variables with 95% bootstrap confidence intervals.

Figure 6 shows, for each variable, how many positions its rank differs between XGBoost and LR, with a 95% confidence interval. Points left of zero are ranked higher by XGBoost and points right of zero are ranked higher by LR. Age stands out with a displacement of -4.9 positions; most other variables move by about two positions or less.

## 3.7. Sensitivity to the Aggregation Estimand and Level

Table 5 and Figure 7 compare the mean |SHAP| and signed-sum estimands. With mean |SHAP|, rankings were stable across five alternative background samples (Spearman 0.976 for XGBoost and 0.977 for LR at the variable level). With the signed-sum estimand, stability across background samples fell to 0.365 and 0.534, and within-model agreement under resampling fell to 0.784 for XGBoost. Cross-model agreement under the signed-sum estimand was 0.555. This behavior is consistent with Equation (6): signed-sum rankings depend on the difference between evaluation and background means and therefore change when either sample changes.

Table 5. Mean Spearman correlation by aggregation estimand and level. Within and cross-model values are means over 15 independent bootstrap units; background stability is the mean pairwise agreement across five background samples of 200 observations with the model held fixed.

| Estimand and level | Within XGBoost | Within LR | XGBoost vs LR | Background stability, XGBoost | Background stability, LR |
| --- | --- | --- | --- | --- | --- |
| Mean $\lvert SHAP \rvert$, 14 variables | 0.990 | 0.980 | 0.845 | 0.976 | 0.977 |
| Signed-sum, 14 variables | 0.784 | 0.893 | 0.555 | 0.365 | 0.534 |
| Mean $\lvert SHAP \rvert$, one-hot | 0.938 | 0.941 | 0.919 | 0.974 | 0.968 |
| Signed-sum, one-hot | 0.843 | 0.910 | 0.794 | 0.821 | 0.773 |

Table 5 compares the two ways of aggregating SHAP values. The last two columns are the most informative: with mean |SHAP|, the variable-level rankings hardly change when another background sample is used (0.976 and 0.977), whereas with the signed-sum estimand they change substantially (0.365 and 0.534). Signed-sum rankings are therefore not stable enough to serve as the primary measure of global importance.

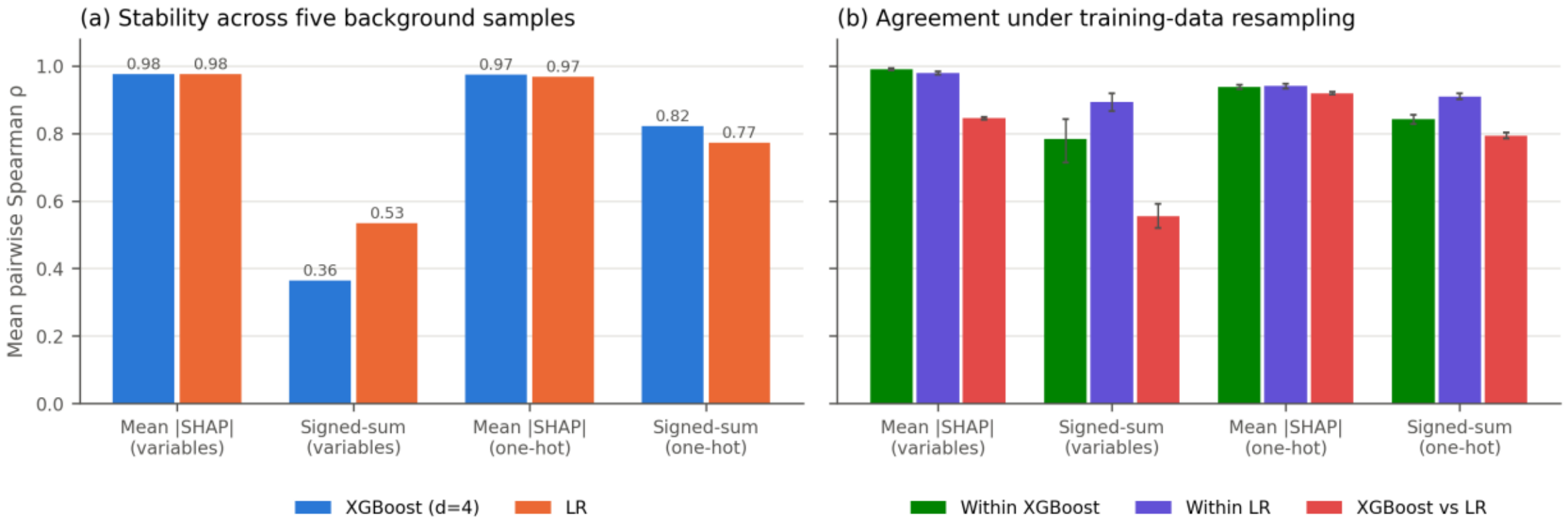

Figure 7. Sensitivity to the aggregation estimand and level: (a) stability of rankings across five background samples; (b) within-model and cross-model agreement under training-data resampling (95% confidence intervals).

Figure 7 presents Table 5 graphically. Panel (a) shows the sharp drop in background stability for the signed-sum estimand, and panel (b) shows that this estimand also lowers within-model and, even more, cross-model agreement under training-data resampling.

## 3.8. Ablation Study

Table 6 and Figure 8 summarize the ablation results at the variable level. Under the reference configuration, cross-model agreement was 0.855 [0.829, 0.864]; with ρ^within = 0.985, the gap Gc of Equation (12) was 0.130 for the reference and remained between 0.104 and 0.165 for all explainer, sample, representation, and hyperparameter ablations. The explanation algorithm had a negligible effect on the rankings: the model-specific explainers and the model-agnostic PermutationExplainer produced identical rankings for both models (Spearman 1.000), and path-dependent TreeSHAP yielded 0.978 for XGBoost. Rankings were also insensitive to the evaluation sample (0.991–0.991 for n = 250 to 2,000) and to the background sample once it contained at least 100 observations (≥ 0.987); a background of 50 observations reduced the agreement of LR with its reference ranking to 0.877. Treating all zero entries as missing in XGBoost left its ranking unchanged (1.000).

The largest effects arose from the aggregation estimand and from LR preprocessing. Replacing mean |SHAP| with the signed-sum estimand reduced agreement with the reference ranking to 0.618 for XGBoost and 0.793 for LR, with wide intervals ([0.204, 0.884] and [0.321, 0.903]). Fitting LR without standardizing the numerical predictors changed its ranking (0.820) and lowered cross-model agreement to 0.662. Stronger LR regularization moved the LR ranking moderately (0.947 at C = 0.01) and slightly increased cross-model agreement (0.881). Changing the XGBoost depth had little effect on its own ranking (0.982–0.987) and moved cross-model agreement between 0.833 and 0.877. Across all ablations other than the aggregation estimand and LR preprocessing, cross-model agreement ranged from 0.820 to 0.881, below the corresponding within-model agreement (≥ 0.947, excluding the 50-observation background).

Table 6. One-factor-at-a-time ablation study at the variable level (mean |SHAP|). Columns 3–4: Spearman correlation between the ablated ranking and the reference ranking of the same model (Sc); column 5: Spearman correlation between XGBoost and LR under the ablation. Brackets show 95% percentile-bootstrap intervals over evaluation rows, except for the background draws (min–max over five draws) and training-data resampling (95% CI over independent units). '–' indicates that the model is not affected.

| Component | Ablation (one change) | XGBoost vs reference | LR vs reference | XGBoost–LR |
|---|---|---|---|---|
| Reference | None (reference configuration) | 1.000 | 1.000 | 0.855 [0.829, 0.864] |
| A. Explainer | PermutationExplainer, both models | 1.000 [0.996, 1.000] | 1.000 [1.000, 1.000] | 0.824 [0.767, 0.857] |
| A. Explainer | Path-dependent TreeSHAP (XGBoost) | 0.978 [0.960, 0.991] | – | 0.837 [0.793, 0.851] |
| B. Background | Background size 50 | 0.960 [0.943, 0.969] | 0.877 [0.873, 0.921] | 0.820 [0.789, 0.848] |
| B. Background | Background size 100 | 0.991 [0.978, 0.998] | 0.987 [0.976, 0.996] | 0.829 [0.811, 0.873] |
| B. Background | Background size 500 | 0.996 [0.982, 1.000] | 0.991 [0.982, 1.000] | 0.846 [0.802, 0.851] |
| B. Background | Five draws of 200 (min–max) | 0.983 [0.956, 1.000] | 0.976 [0.952, 0.996] | 0.831 [0.811, 0.846] |
| C. Evaluation | New evaluation sample, n = 250 | 0.991 [0.938, 0.996] | 0.991 [0.967, 0.996] | 0.842 [0.795, 0.877] |
| C. Evaluation | New evaluation sample, n = 500 | 0.991 [0.963, 1.000] | 0.991 [0.971, 1.000] | 0.829 [0.807, 0.864] |
| C. Evaluation | New evaluation sample, n = 2,000 | 0.991 [0.987, 1.000] | 0.991 [0.982, 1.000] | 0.829 [0.824, 0.855] |
| D. Aggregation | Signed-sum instead of mean $\lvert SHAP \rvert$ | 0.618 [0.204, 0.884] | 0.793 [0.321, 0.903] | 0.763 [0.345, 0.914] |
| E. Model | XGBoost max_depth = 1 | 0.982 [0.974, 0.982] | – | 0.877 [0.859, 0.890] |
| E. Model | XGBoost max_depth = 2 | 0.987 [0.971, 0.991] | – | 0.833 [0.811, 0.864] |
| E. Model | XGBoost max_depth = 6 | 0.987 [0.982, 0.996] | – | 0.842 [0.824, 0.864] |
| E. Model | LR C = 0.01 | – | 0.947 [0.943, 0.969] | 0.881 [0.873, 0.899] |
| E. Model | LR C = 0.1 | – | 0.956 [0.952, 0.982] | 0.877 [0.853, 0.916] |
| E. Model | LR C = 100 | – | 1.000 [0.987, 1.000] | 0.855 [0.824, 0.864] |
| E. Model | LR without standardization | – | 0.820 [0.802, 0.864] | 0.662 [0.635, 0.670] |
| E. Model | XGBoost, zeros as missing (CSR) | 1.000 [0.987, 1.000] | – | 0.855 [0.824, 0.866] |
| F. Training data | Bootstrap resampling (B = 30) | 0.990 [0.987, 0.994] | 0.980 [0.974, 0.985] | 0.845 [0.841, 0.849] |

Table 6 is read by comparing each row with the reference row. Columns 3 and 4 show how much the ranking of each model changes when one component is altered; values close to 1.000 mean that the component hardly matters. Column 5 shows the cross-model agreement under the change; values that stay between 0.820 and 0.881 mean that the change does not remove the gap between the models. Only the signed-sum estimand and LR without standardization move clearly outside these ranges.

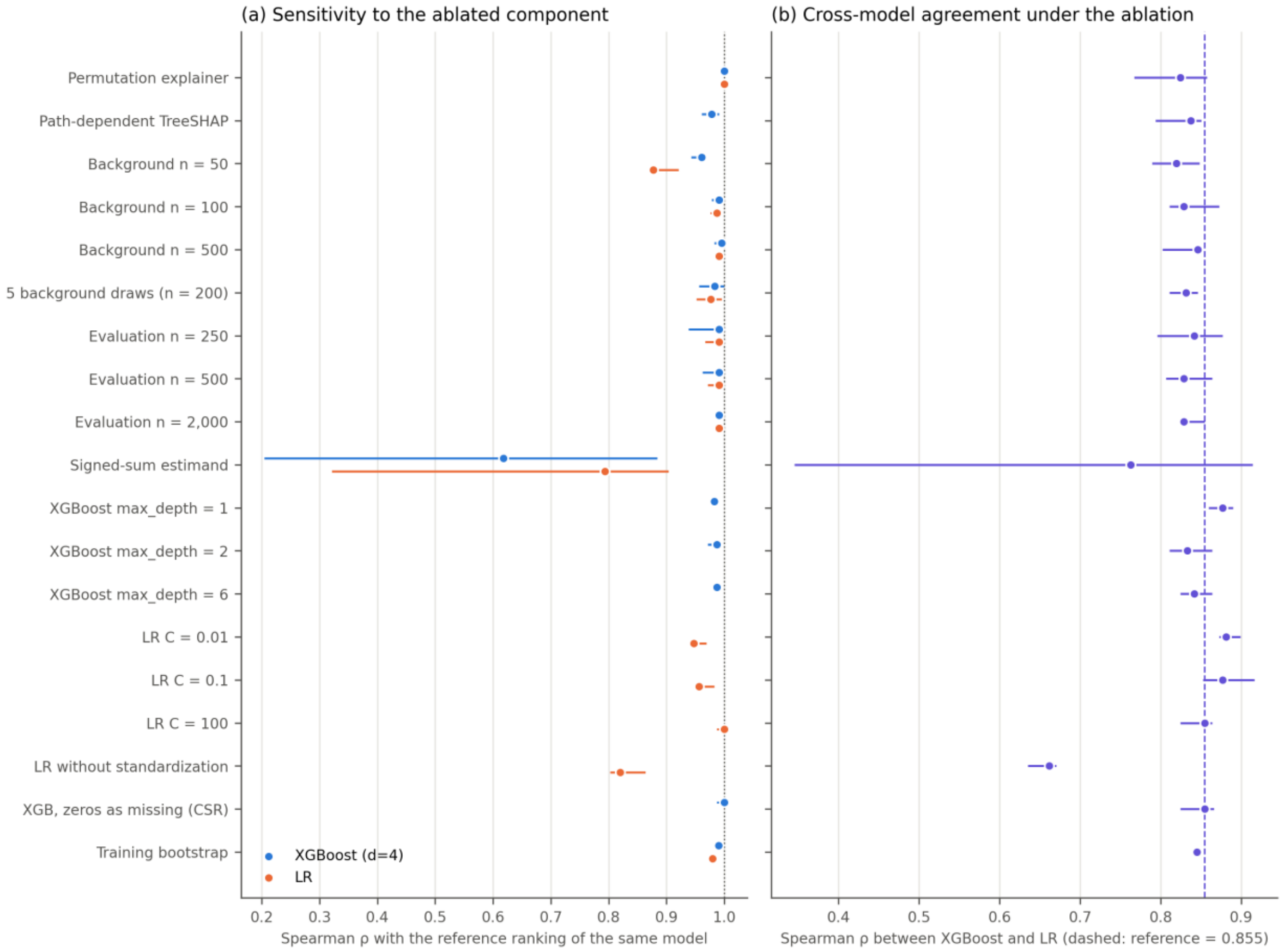

Figure 8. Ablation study at the variable level: (a) agreement between the ablated ranking and the reference ranking of the same model; (b) agreement between XGBoost and LR under each ablation, with the reference value as a dashed line.

Figure 8 summarizes Table 6. In panel (a), almost all points lie close to 1.0, showing that most components have little effect on the rankings; the exceptions are the signed-sum estimand and the unstandardized LR. In panel (b), nearly all points stay close to the dashed reference line (0.855) and well below the within-model level, which confirms that the gap is robust to these choices.

# 4. DISCUSSION

## 4.1. Reproducible Within Models, Divergent Across Models

The results show that, in this setting, global SHAP rankings were highly reproducible within each model but agreed less between models. This held for both models under a common source of variation, for four agreement metrics, for the additional model families, and under all ablations except those that changed the estimand or LR preprocessing. Repetition stability within a fixed pipeline therefore does not, on its own, indicate that an explanation is independent of model choice: an analyst who trained only XGBoost would consistently report age as the second most important variable, whereas an analyst who trained only LR would consistently report capital-gain in that position.

## 4.2. Sources of the Divergence

The ablation and model comparisons help to narrow down where the divergence arises. The explanation algorithm, the evaluation sample, the background sample (from 100 observations upward), and the sparse or dense representation had little influence. Removing feature interactions with the depth-1 XGBoost model increased agreement with LR only slightly, and the boosting models agreed closely with each other. The remaining divergence is therefore most plausibly associated with the difference in functional form between linear and tree-based models, for example in how non-linear effects of numerical variables such as age are represented, together with model-specific preprocessing such as standardization for LR. Because the ablation varied one component at a time, it does not provide a causal decomposition of these factors.

## 4.3. Rank Correlation, Top-k Overlap, and Magnitude Association

The metrics captured different aspects of agreement. At the one-hot level, the cross-model Spearman correlation was high (0.919), yet the two models shared only 0.429 of their Top-5 features, because the overall rank correlation is dominated by the many low-importance indicator columns on which the models agree. The Pearson correlation between importance scores (0.830 at the one-hot level and 0.843 at the variable level) is an exploratory measure of magnitude association and should not be interpreted as ranking agreement. Reporting rank correlation and top-k overlap together therefore gives a more complete description than any single statistic.

## 4.4. Choice of Estimand and Level of Aggregation

Two analyst choices had larger effects than any explainer setting. The signed-sum estimand produced rankings that changed with the background and evaluation samples, which follows from Equation (6), and is therefore not recommended as a primary measure of global importance. Rankings over one-hot columns were dominated by rare categories with near-zero attributions, so that large displacements of individual indicators mainly reflect ties and noise; aggregating attributions to the original variables with Equation (4) yields more interpretable comparisons. Comparative SHAP studies should state both choices explicitly.

## 4.5. Practical Implications

For practitioners who use SHAP to support decisions, the results suggest four practices: assessing explanation stability with a source of variation that applies to all compared models, such as resampling of the training data; comparing global rankings across at least two model families before treating a feature as generally important; reporting rank correlation and top-k overlap together, with confidence intervals; and reporting the preprocessing, background sample, and aggregation rule as part of the explanation, preferably using mean |SHAP| at the level of the original variables.

## 4.6. Limitations

The study uses a single dataset, so the size of the cross-model divergence may differ for other data; the notebook already supports a second benchmark (Default of Credit Card Clients), and repeating the analysis on that dataset would show whether the main finding generalizes beyond Adult. Model hyperparameters were fixed rather than tuned, and the ablation varied components one at a time without examining interactions between them. The inferential analysis treats bootstrap resamples of one dataset as units and therefore describes variation due to training-data resampling rather than population-level uncertainty, and the number of units limits the attainable p-values. The Random Forest was explained on the probability scale; although rank-based measures are unaffected, magnitudes are not directly comparable with the other models. Finally, SHAP rankings describe model behavior and do not establish causal effects of the variables on income.

## 4.7. Relation to Previous Studies

These results are in line with prior work that regards explanation stability as dependent on the predictive model, the data representation, and the explanation procedure [2]–[6], [11]–[16]. Earlier comparisons of global rankings across algorithms [15], [16] reported varying degrees of agreement between models; the present results add that, in this setting, the divergence is not caused by run-to-run instability, because cross-model agreement (Spearman 0.845) was clearly below the within-model agreement of both models (0.990 and 0.980). The contribution of this study is more modest than a new method or a general claim of instability: it is an integrated empirical comparison that separates within-model reproducibility from cross-model agreement under a common source of variation, quantifies the uncertainty of both, and uses ablation to examine which pipeline components influence the comparison.

## 5. CONCLUSION

Regarding RQ1, global SHAP rankings were highly reproducible within both models when the training data were resampled (Spearman 0.990 for XGBoost and 0.980 for LR), so the stability of each explanation, taken alone, was not in doubt. Regarding RQ2, this reproducibility did not carry over to agreement between the models: XGBoost and LR ranked the variables consistently but differently (Spearman 0.845), and the difference was systematic across all independent units. Regarding RQ3, the disagreement was concentrated in a few variables, above all age, which XGBoost ranked second and LR placed at an average rank of 6.9. Regarding RQ4, the explainer, the background and evaluation samples, the input representation, and the examined hyperparameters did not close the gap (cross-model Spearman 0.820–0.881), whereas the aggregation estimand and LR preprocessing changed the rankings more than any explainer setting.

A reproducible SHAP ranking should therefore be read as a property of a specific model and pipeline, not of the prediction task: a reproducible explanation within a model is not necessarily an agreed explanation across models.

Future work could examine additional datasets and model families, interactions between pipeline components, and explanation methods other than SHAP.

## DATA AND CODE AVAILABILITY

The Adult dataset is publicly available from the UCI Machine Learning Repository [28]. The notebook used to run all experiments, together with its configuration, stored replicates, and the files from which all tables and figures were produced, is available from the corresponding author upon request and at [repository link to be added].

## CONFLICT OF INTEREST

The authors declare that there is no conflict of interest between the authors or with research object in this paper.

## SUBMISSION CHECK-LIST (MUST BE INCLUDED IN ARTICLE FILE)

All items must be YES before submitting to Jurnal Teknik Informatika (JUTIF) in order to make sure a manuscript well-prepared within a high standard. Please put X in column Yes after checking each item

| | **General Format** | | |
|---|---|---|---|
| **No** | **Item** | **Yes** | **No** |
| 1 | I have prepared the manuscript using “JUTIF-Template.docx” | v | |
| 2 | The manuscript is written in single or double column using Times New Roman 11 pt font | v | |
| 3 | Title is matching with the focus of the manuscript | v | |
| 4 | I have complete authors information: | v | |
| | a. Affiliation of all authors | v | |
| | b. Indicate one of the authors is the corresponding author | v | |
| | c. Email of corresponding author | v | |
| 5 | The length of the manuscript is not less than 3500 words (excluding abstract, author information and reference list) | v | |
| 6 | The manuscript contains the core contents: introduction with literature review, method, results, discussion, conclusion, conflict of interest, references | v | |
| 7 | Contains maximum 2 level of sections | v | |
| | | | |
| | **Abstract** | | |
| **No** | **Item** | **Yes** | **No** |
| 1 | The abstract is written between 150 – 250 words | v | |
| 2 | contains the purpose | v | |
| 3 | contains the method / research approach | v | |
| 4 | contains the results / conclusion | v | |
| 5 | contains novelty/originality/important findings/impact | v | |
| 6 | The abstract is completed with keywords | v | |
| | | | |
| | **Figures (if applicable)** | | |
| **No** | **Item** | **Yes** | **No** |
| 1 | All figures are clear and readable (image, text and legend) with high resolution | v | |
| 2 | All figures are in formal style, without redundant title | v | |
| 3 | All information in the figure are in English and all decimal written in international standard, using point (.) not comma (,) | v | |
| 4 | All figures have captions (at the bottom) with consecutive numbers | v | |
| 5 | All figures are cited in the text using consistent citation style | v | |
| 6 | Never citing figure using below and above, but using the number of figure | v | |
| | **Tables (if applicable)** | | |
| **No** | **Item** | **Yes** | **No** |
| 1 | All texts in tables are clear and readable | v | |
| 2 | All tables are in formal style | v | |
| 3 | All information in the table are in English and all decimal written in international standard, using point (.) not comma (,) | v | |
| 4 | All tables are captioned on top with consecutive numbers | v | |
| 5 | All tables are cited in the text using consistent citation | v | |
| 6 | Never citing table using below and above, but using the number of table | v | |
| **Equations (if applicable)** | | | |
| **No** | **Item** | **Yes** | **No** |
| 1 | All equations are written using editor tool (editable), not a cropped image | v | |
| 2 | All equations are captioned on top with consecutive numbers | v | |
| 3 | All equations are cited in the text using consistent citation | v | |
| 4 | Never citing equation using below and above, but using the number of equation | v | |
| **References** | | | |
| **No** | **Item** | **Yes** | **No** |
| 1 | Reference list and citation consistently follows the IEEE style | v | |
| 2 | Journal names in the reference list are not in abbreviated format, but it should be in full name format | v | |
| 3 | All references are cited in the text | v | |
| 4 | Citation in the text follows general consistent citation rules | v | |
| 5 | Paper cites at least 25 references | v | |
| 6 | Book sources are not more than 20% of the reference list | v | |
| 7 | 80% of references should came from journals/conferences | v | |
| 8 | If references comes from journals, it should mention name of journal, volume, no, page, and DOI. | v | |
| 9 | Self-citation in the list is not more than 3 | v | |
| 10 | Write all authors in the reference list unless authors more than 7 (Write the first 6, then et al.) | v | |